\documentclass[journal,10pt]{IEEEtran}
\usepackage{amsmath,amssymb,amsthm,bm}
\usepackage{graphicx,mathtools}
\usepackage{cite}
\usepackage{tikz}
\usetikzlibrary{arrows.meta,calc,positioning}
\usepackage[hidelinks]{hyperref}
\graphicspath{{figures/}}

\newtheorem{proposition}{Proposition}
\DeclareMathOperator{\diag}{diag}
\DeclareMathOperator{\Rea}{Re}
\DeclareMathOperator{\Ima}{Im}
\newcommand{\HH}{\mathbf H}
\newcommand{\uu}{\mathbf U}
\newcommand{\vv}{\mathbf V}
\newcommand{\xx}{\mathbf x}
\newcommand{\QQ}{\mathbf Q}
\newcommand{\RR}{\mathbb R}
\newcommand{\ee}{\mathbf E}

\title{Rate-Aware True-Time-Delay Design for Wideband Line-of-Sight MIMO}
\author{Alireza~Shokrani,
        Mohammad~M.~Mojahedian,
        Rouhollah~Amiri,
        and Mohammad~H.~Yassaee
\thanks{The authors are with the Department of Electrical
Engineering, Sharif University of Technology, Tehran, Iran
(e-mails: alireza.shokrani@sharif.edu,
mojahedian@sharif.edu, amiri@sharif.edu, yassaee@sharif.edu).}%
}

\begin{document}
\maketitle

\begin{abstract}
In wideband line-of-sight (LoS) multiple-input multiple-output (MIMO) links, the spatial-wideband effect causes inter-stream interference. To mitigate this effect, we develop a rate-aware design of per-antenna true-time delays at both arrays, accommodating fixed precoding and combining within each subband. A second-order expansion of spectral efficiency yields a concave quadratic objective, whose unconstrained maximizer follows from a linear system. Numerical results demonstrate substantial spectral efficiency gains over conventional delay-spread minimization, particularly with few subbands, while iterative refinement provides only marginal additional gains.
\end{abstract}


\section{Introduction}
The demand for higher data rates is driving wireless communications toward the sub-terahertz and terahertz (THz) bands, where substantially wider bandwidths are available \cite{rappaport2019,jiang2024}. Since propagation at these frequencies is particularly susceptible to blockage, line-of-sight (LoS) links are attractive for short-range and fixed wireless applications. Moreover, as the wavelength decreases, arrays of modest physical size can support multiple spatial streams even in pure LoS conditions, provided that the array apertures and link distance allow for sufficiently strong spatial modes \cite{do2021,bohagen2007}.

As the bandwidth grows, however, the differences in propagation delays across antenna pairs become comparable to the symbol period, giving rise to the spatial-wideband effect (SWE) \cite{wang2018spatial,mojahedian2022spatial}. In phased-array beamforming, the SWE manifests itself as beam squint or, with spherical wavefronts, as frequency-dependent misfocus \cite{dai2022,cui2024}. To mitigate these effects, true-time-delay (TTD) networks have been incorporated into hybrid beamforming architectures, with particular attention to hardware constraints \cite{nguyen2024,najjar2024,yan2022fixed}. Rate-based designs have also been investigated for systems serving single-antenna users, where the transmit-side TTDs and subcarrier-dependent digital precoders are jointly optimized under a limited number of RF chains \cite{wang2025,zlatanov2026mixer,wang2024config}. In point-to-point LoS MIMO, TTDs at both arrays can serve a different purpose: extending the frequency range over which a fixed precoder and combiner can maintain high spectral efficiency.

One way to mitigate the SWE is to partition the bandwidth into subbands and tailor the precoder and combiner to each; depending on the array orientations, however, a fine partition may be required \cite{mojahedian2022spatial,parvini2025}. Per-antenna delay lines at both arrays can alleviate this burden, and complementary solutions using discrete Fourier transform precoding and reception \cite{mojahedian2022dft} or unprecoded transmission with delay-and-add reception \cite{attarifar2022reduced} have been developed. The parabolic-wavefront model in \cite{mojahedian2023wide} also enables efficient precoding and reception. The delay design in \cite{mojahedian2022spatial} minimizes the overall delay spread, yet the authors observed that this criterion can reduce spectral efficiency for parallel arrays, motivating a rate-based design.

In this letter, we optimize a common set of transmit and receive delays for any prescribed number of subbands. Since each subband uses its center-frequency singular vectors and power allocation, the delays affect the rate only away from the centers. We show that maximizing the second-order term of the average rate is a concave quadratic problem, establish its connection with delay-spread minimization, and derive the exact rate gradient for optional refinement. Numerically, rate-aware delays can attain the spectral efficiency of the conventional criterion with fewer subbands.

Section~\ref{sec:model} describes the channel and subband processing, Section~\ref{sec:design} develops the delay design, and Sections~\ref{sec:results} and~\ref{sec:conclusion} present the numerical results and conclusions, respectively.

\section{Channel Model and Subband Processing}\label{sec:model}
\subsection{Channel and Array Geometry}

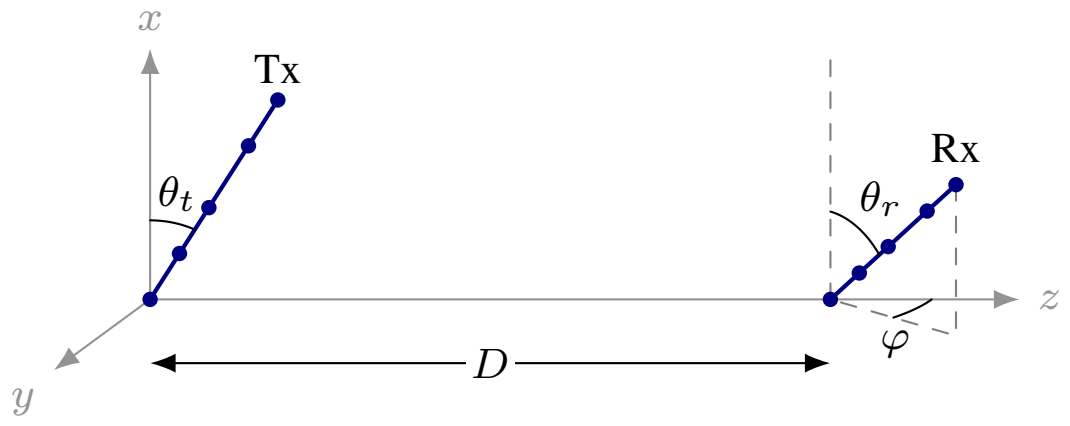
\begin{figure}[!t]
\centering
% Original schematic, drawn from the coordinate definitions in Eq. (1).
\begin{tikzpicture}[x={(0cm,0.83cm)},y={(-0.49cm,-0.36cm)},z={(1.0cm,0cm)},font=\footnotesize,>=Latex,line cap=round,line join=round]
\coordinate (T) at (0,0,0);
\coordinate (R) at (0,0,4.5);
\coordinate (TP) at ({1.80*cos(28)},0,{1.80*sin(28)});
\coordinate (RP) at ({1.80*cos(48)},{1.80*sin(48)*sin(30)},{4.5+1.80*sin(48)*cos(30)});
\coordinate (RQ) at (0,{1.80*sin(48)*sin(30)},{4.5+1.80*sin(48)*cos(30)});
\draw[->,gray!85] (T)--(2.0,0,0) node[above]{$x$};
\draw[->,gray!85] (T)--(0,1.3,0) node[below left]{$y$};
\draw[->,gray!85] (T)--(0,0,5.75) node[right]{$z$};
\draw[gray,dashed] (R)--(1.95,0,4.5);
%\draw[gray,dashed] (R)--(0,1.45,4.5);
\draw[gray,dashed] (RP)--(RQ)--(R);
\draw[thick,blue!50!black] (T)--(TP);
\draw[thick,blue!50!black] (R)--(RP);
\foreach \a in {0,0.23,0.46,0.77,1}{
 \fill[blue!50!black] ($(T)!\a!(TP)$) circle (1.45pt);
 \fill[blue!50!black] ($(R)!\a!(RP)$) circle (1.45pt);
}
\draw[thin] plot[domain=0:28,samples=20,variable=\t] ({0.63*cos(\t)},0,{0.63*sin(\t)});
\node[anchor=east,inner sep=1pt] at (0.84,0,0.35) {$\theta_t$};
\draw[thin] plot[domain=0:48,samples=20,variable=\t] ({0.70*cos(\t)},{0.70*sin(\t)*sin(30)},{4.5+0.70*sin(\t)*cos(30)});
\node[anchor=west,inner sep=1pt] at (0.8,0,4.65) {$\theta_r$};
\draw[thin] plot[domain=0:30,samples=25,variable=\t] (0,{0.67*sin(\t)},{4.5+0.67*cos(\t)});
\node[below,inner sep=1pt] at (0,0.45,5.15) {$\varphi$};
\draw[<->] ([yshift=-12pt]T)--node[fill=white,inner sep=1pt]{$D$}([yshift=-12pt]R);
\node[above,inner sep=3pt] at (TP) {Tx};
\node[above,inner sep=4pt] at (RP) {Rx};
\end{tikzpicture}
\caption{Geometry of the transmit and receive uniform linear arrays.}
\label{fig:geometry}
\end{figure}

As illustrated in Fig.~\ref{fig:geometry}, we consider two uniform linear arrays (ULAs) with $N_t$ transmit and $N_r$ receive antennas. The first elements are separated by a distance $D$ along the $z$-axis. The angles $\theta_t$ and $\theta_r$ are measured from the $x$-axis, and $\varphi$ is the receive azimuth measured from the $z$-axis in the $yz$-plane. For element spacings $d_t$ and $d_r$, the displacement from transmit element $m$ to receive element $n$ has components
\begin{equation}
\begin{aligned}
\Delta x_{n,m}&=nd_r\cos\theta_r-md_t\cos\theta_t,\\
\Delta y_{n,m}&=nd_r\sin\theta_r\sin\varphi,\\
\Delta z_{n,m}&=D+nd_r\sin\theta_r\cos\varphi-md_t\sin\theta_t,
\end{aligned}
\label{eq:geometry}
\end{equation}
where $0\le m<N_t$ and $0\le n<N_r$. The distance between these elements and the corresponding propagation delay are
\[
 D_{n,m}=\sqrt{\Delta x_{n,m}^2+\Delta y_{n,m}^2+\Delta z_{n,m}^2},
 \qquad \tau_{n,m}=\frac{D_{n,m}}{c},
\]
where $c$ is the speed of light. We assume a known, static LoS channel and normalize the common path gain to unity. At frequency offset $f$ from the carrier $f_c$, the channel is
\begin{equation}
 [\HH_0(f)]_{n,m}=\exp\{-j2\pi(f_c+f)\tau_{n,m}\}.
 \label{eq:base}
\end{equation}

\begin{figure}[!t]
\centering
\begin{tikzpicture}[
    font=\footnotesize,
    line width=0.6pt,
    block/.style={
        draw,
        rounded corners=1.5pt
    },
    ttd/.style={
        draw,
        fill=gray!5
    },
    arrow/.style={
        -{Latex[length=1.7mm,width=1.2mm]}
    }
]

% Main blocks
\draw[block] (0.30,-0.65) rectangle (1.95,0.65);
\draw[block] (3.57,-0.65) rectangle (4.87,0.65);
\draw[block] (6.49,-0.65) rectangle (8.14,0.65);

% Main block labels
\node at (1.125,0) {Precoder};
\node at (4.220,0) {$\mathbf{H}_0(f)$};
\node at (7.315,0) {Combiner};

% Identical TTD rectangles
\foreach \x in {2.25,5.17}{
    \foreach \y in {-0.39,0.39}{
        \draw[ttd]
            (\x,\y-0.19)
            rectangle
            (\x+1.02,\y+0.19);
    }
}

% TTD labels
\node at (2.76, 0.39) {$\alpha_0$};
\node at (2.76,-0.39) {$\alpha_{N_t-1}$};

\node at (5.68, 0.39) {$\beta_0$};
\node at (5.68,-0.39) {$\beta_{N_r-1}$};

% Vertical dots
\foreach \x in {2.76,5.68}{
    \foreach \y in {-0.09,0,0.09}{
        \fill (\x,\y) circle (0.45pt);
    }
}

% TTD bank labels
\node at (2.76,0.83) {Tx TTDs};
\node at (5.68,0.83) {Rx TTDs};

% Subband labels
\node at (1.125,-0.85) {Subband $\ell$};
\node at (7.315,-0.85) {Subband $\ell$};

% Input and output arrows
\draw[arrow] (0,0) -- (0.30,0);
\draw[arrow] (8.14,0) -- (8.44,0);

\node[above=1pt] at (0.15,0) {$\mathbf{s}$};
\node[above=1pt] at (8.29,0) {$\hat{\mathbf{s}}$};

% Equal-length internal arrows
\foreach \y in {-0.39,0.39}{
    \draw[arrow] (1.95,\y) -- (2.25,\y);
    \draw[arrow] (3.27,\y) -- (3.57,\y);
    \draw[arrow] (4.87,\y) -- (5.17,\y);
    \draw[arrow] (6.19,\y) -- (6.49,\y);
}

\end{tikzpicture}
\caption{Subband precoding and combining with shared per-antenna TTDs at both arrays.}
\label{fig:delaylines}
\end{figure}
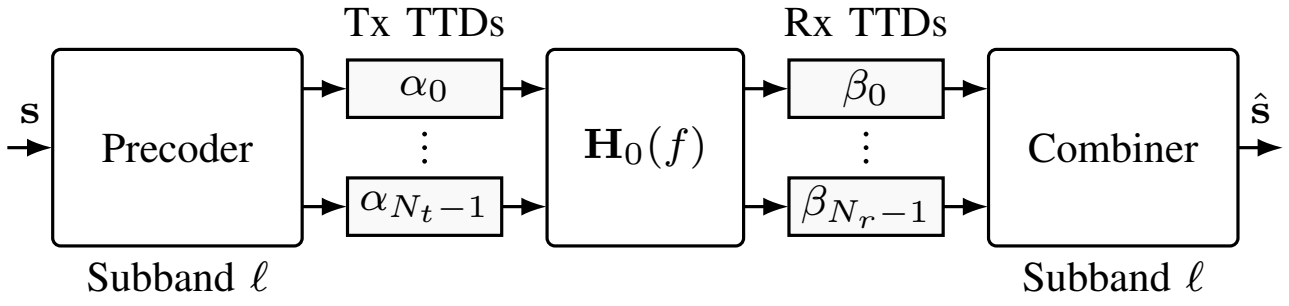

As shown in Fig.~\ref{fig:delaylines}, the transmitter applies a delay $\alpha_m$ to the signal at antenna $m$ after precoding, and the receiver applies a delay $\beta_n$ to the signal at antenna $n$ before combining. All subbands share the same delays, whose carrier-frequency phases can be absorbed into the precoder and combiner. We collect them in $\xx=[\bm\alpha^{\mathsf T}\ \bm\beta^{\mathsf T}]^{\mathsf T}$ and write the resulting path delays as
\begin{equation}
 X_{n,m}(\xx)=\tau_{n,m}+\alpha_m+\beta_n.
 \label{eq:X}
\end{equation}
With the transmit and receive delay matrices
\[
 \mathbf D_\alpha(f)=\diag_m(e^{-j2\pi f\alpha_m}),\quad
 \mathbf D_\beta(f)=\diag_n(e^{-j2\pi f\beta_n}),
\]
the effective baseband channel is
\begin{equation}
 \HH(f;\xx)=\mathbf D_\beta(f)\HH_0(f)\mathbf D_\alpha(f).
 \label{eq:Heff}
\end{equation}
Both diagonal matrices are unitary. Thus, the delays can change the singular vectors at each frequency while leaving all singular values unchanged.

\subsection{Stream Coupling Within a Subband}

We divide the band $[-B/2,B/2]$ into $L$ intervals of width $h=B/L$ centered at $f_\ell=-B/2+(\ell-\tfrac12)h$, $\ell=1,\ldots,L$. Let $N_s=\min(N_t,N_r)$. At each center, we compute the thin singular value decomposition (SVD)
\begin{equation}
 \HH_\ell\triangleq\HH_0(f_\ell)=\uu_\ell\bm\Sigma_\ell\vv_\ell^{\mathsf H},
 \qquad \bm\Sigma_\ell=\diag_{k=1}^{N_s}(\sigma_{\ell,k}).
 \label{eq:svd}
\end{equation}
The precoder $\mathbf D_\alpha^{\mathsf H}(f_\ell)\vv_\ell$ and receive basis $\mathbf D_\beta(f_\ell)\uu_\ell$ diagonalize \eqref{eq:Heff} at $f_\ell$. We hold both fixed over subband $\ell$. At offset $\delta=f-f_\ell$, the phase corrections at $f_\ell$ cancel, leaving the stream channel
\begin{equation}
 \mathbf G_\ell(\delta;\xx)=
 \uu_\ell^{\mathsf H}\!\left[\HH_\ell\odot
 e^{-j2\pi\delta\mathbf X(\xx)}\right]\!\vv_\ell,
 \label{eq:G}
\end{equation}
where $\odot$ and the exponential act entrywise. In particular, $\mathbf G_\ell(0;\xx)=\bm\Sigma_\ell$ for every $\xx$. All delay settings therefore give the same rate at the subband centers. They differ in how rapidly the streams lose gain and interfere with one another away from those centers. We need only one SVD per subband throughout the delay optimization.

\subsection{Spectral Efficiency and Capacity}

Let $P$ denote the total transmit power and $N_0$ the noise spectral density. We express power spectral densities in units of $P/B$, so that $\nu=N_0B/P$ is the normalized noise level. Waterfilling jointly over the $LN_s$ center gains gives
\begin{equation}
 p_{\ell,k}=\left[\mu_{\rm s}-\frac{\nu}{\sigma_{\ell,k}^2}\right]^+,
 \qquad \frac{1}{L}\sum_{\ell,k}p_{\ell,k}=1,
 \label{eq:discretewf}
\end{equation}
where $[a]^+=\max\{a,0\}$, $\mu_{\rm s}$ is the water level, and zero singular values receive zero power. Stream $k$ in subband $\ell$ thus uses power $Pp_{\ell,k}/L$. We keep $p_{\ell,k}$ constant within the subband and decode each stream separately, treating interference as noise. Let $G_{\ell,k,i}=[\mathbf G_\ell(\delta;\xx)]_{k,i}$. The signal-to-interference-plus-noise ratio (SINR) of stream $k$ is
\begin{equation}
 \mathrm{SINR}_{\ell,k}(\delta;\xx)=
 \frac{p_{\ell,k}|G_{\ell,k,k}|^2}
 {\nu+\sum_{i\ne k}p_{\ell,i}|G_{\ell,k,i}|^2}.
 \label{eq:sinr}
\end{equation}
The sum rate at offset $\delta$ and the spectral efficiency averaged over the band, both in bit/s/Hz, are
\begin{align}
 r_\ell(\delta;\xx)&=\sum_{k=1}^{N_s}\log_2\!\left(1+
 \mathrm{SINR}_{\ell,k}(\delta;\xx)\right),\label{eq:density}\\
 R_L(\xx)&=\frac1B\sum_{\ell=1}^L
 \int_{-h/2}^{h/2}r_\ell(\delta;\xx)\,d\delta.
 \label{eq:rate}
\end{align}

For comparison, let the singular vectors and power allocation vary continuously with frequency \cite{mojahedian2022spatial}. With $\sigma_k(f)$ denoting the singular values of $\HH_0(f)$, waterfilling over frequency and spatial modes yields the full-band capacity
\begin{equation}
 C(B)=\frac1B\sum_k\int_{-B/2}^{B/2}
 \log_2\!\left(1+\tfrac{\sigma_k^2(f)}{\nu}
 \left[\mu_{\rm c}-\tfrac{\nu}{\sigma_k^2(f)}\right]^+\right)df,
 \label{eq:capacity}
\end{equation}
where the water level $\mu_{\rm c}$ satisfies
\begin{equation}
 \frac1B\sum_{k=1}^{N_s}\int_{-B/2}^{B/2}
 \left[\mu_{\rm c}-\frac{\nu}{\sigma_k^2(f)}\right]^+df=1.
 \label{eq:contwf}
\end{equation}
Since \eqref{eq:Heff} preserves the singular values, $C(B)$ bounds $R_L(\xx)$ from above for every $L$ and every choice of delays.

\section{Delay Design From the Rate Curvature}\label{sec:design}
\subsection{Expansion About the Subband Centers}

The center rates are delay-independent, while the first-order term vanishes upon averaging over symmetric subbands. We thus maximize the mean rate curvature at the subband centers.

For brevity, write $\mathcal M_\ell(\mathbf Y)=\uu_\ell^{\mathsf H}(\HH_\ell\odot\mathbf Y)\vv_\ell$ and set
\begin{equation}
 \mathbf A_\ell=\mathcal M_\ell(\mathbf X),\qquad
 \mathbf Z_\ell=\mathcal M_\ell(\mathbf X^{\odot 2}),
 \label{eq:AZ}
\end{equation}
where $\mathbf X^{\odot 2}$ denotes the entrywise square. Expanding \eqref{eq:G} about $\delta=0$ gives
\begin{equation}
 \mathbf G_\ell=\bm\Sigma_\ell-j2\pi\delta\,\mathbf A_\ell
 -\frac{(2\pi\delta)^2}{2}\mathbf Z_\ell+\mathcal O(\delta^3).
 \label{eq:Gexp}
\end{equation}
Suppressing $\ell$, we expand the numerator and denominator of \eqref{eq:sinr} in powers of $2\pi\delta$. The resulting signal and interference coefficients are
\begin{equation}
\begin{aligned}
 S_{0,k}&=p_k\sigma_k^2,\\
 S_{1,k}&=2p_k\sigma_k\Ima\{A_{k,k}\},\\
 S_{2,k}&=p_k\bigl(|A_{k,k}|^2-\sigma_k\Rea\{Z_{k,k}\}\bigr),\\
 I_{2,k}&=\sum_{i\ne k}p_i|A_{k,i}|^2.
\end{aligned}
\label{eq:Scoeff}
\end{equation}
The interference starts at second order because $\mathbf G_\ell(0;\xx)$ is diagonal. Expanding $r_\ell(\delta;\xx)$ in \eqref{eq:density} about $\delta=0$, we find that stream $k$ contributes $\phi_{\ell,k}(\xx)/\ln 2$ to the coefficient of $(2\pi\delta)^2$. As shown in Appendix~\ref{app:rate},
\begin{equation}
 \phi_{\ell,k}(\xx)=
 \frac{S_{2,k}}{\nu+S_{0,k}}
 -\frac{S_{0,k}I_{2,k}}{\nu(\nu+S_{0,k})}
 -\frac{S_{1,k}^2}{2(\nu+S_{0,k})^2}.
 \label{eq:phi}
\end{equation}
Writing $\mathbf T=[\tau_{n,m}]$ and restoring $\ell$, we have
\begin{equation}
\begin{aligned}
 \mathbf A_\ell(\xx)={}&\mathcal M_\ell(\mathbf T)
 +\uu_\ell^{\mathsf H}\diag(\bm\beta)\uu_\ell\bm\Sigma_\ell\\
 &+\bm\Sigma_\ell\vv_\ell^{\mathsf H}\diag(\bm\alpha)\vv_\ell.
\end{aligned}
\label{eq:Adecomp}
\end{equation}
The projected delay matrices are Hermitian, so the two delay-dependent terms have real diagonals. Consequently, $S_{1,k}$ is independent of $\xx$, and only the first two terms of \eqref{eq:phi} matter for delay optimization: desired-signal gain and inter-stream interference. Define the mean center rate and the normalized curvature by
\begin{align}
 R_{c,L}&=\frac1L\sum_{\ell,k}
 \log_2\!\left(1+\frac{p_{\ell,k}\sigma_{\ell,k}^2}{\nu}\right),
 \label{eq:center}\\
 \Phi_L(\xx)&=\frac1{L\ln 2}\sum_{\ell,k}\phi_{\ell,k}(\xx).
 \label{eq:Phi}
\end{align}
Over each subband, odd powers of $\delta$ integrate to zero and the mean of $(2\pi\delta)^2$ is $\pi^2h^2/3$. Hence, for fixed delays and noise level,
\begin{equation}
 R_L(\xx)=R_{c,L}+\frac{\pi^2h^2}{3}\Phi_L(\xx)+\mathcal O(h^4).
 \label{eq:expansion}
\end{equation}
While $R_{c,L}$ represents the center-sampled rate and need not bound $R_L$, the approximation in \eqref{eq:expansion} concerns the frequency offset. For any finite $L$, $\Phi_L$ is exactly quadratic in $\xx$, since $\mathbf A_\ell$ is affine and $\mathbf Z_\ell$ is quadratic in the delays.

\subsection{Concavity and Optimal Delays for the Quadratic Model}

For each subband, fix its normalized power $P_\ell=\sum_k p_{\ell,k}$ and define the largest rate attainable at frequency $f$ with this power as
\begin{equation}
 C_\ell(f)=\max_{\substack{q_k\ge0\\\sum_kq_k=P_\ell}}
 \sum_k\log_2\!\left(1+\frac{q_k\sigma_k^2(f)}{\nu}\right).
 \label{eq:envelope}
\end{equation}
Unlike \eqref{eq:contwf}, \eqref{eq:envelope} allocates power among spatial modes at fixed total power $P_\ell$.

\begin{proposition}
Under \eqref{eq:discretewf}, if each $C_\ell(f)$ is twice differentiable in a neighborhood of $f_\ell$, then $\Phi_L$ is concave in $\xx$.
\end{proposition}
\begin{IEEEproof}
Fix the delays $\xx$. At the subband center, the rate in \eqref{eq:density} attains the upper bound \eqref{eq:envelope}. Appendix~\ref{app:bound} shows that
\begin{equation}
 \frac{8\pi^2}{\ln 2}\sum_k\phi_{\ell,k}(\xx)
 =\frac{\partial^2 r_\ell}{\partial\delta^2}(0;\xx)
 \le C_\ell''(f_\ell),
 \label{eq:curvaturebound}
\end{equation}
where $C_\ell''(f_\ell)$ denotes the second derivative of $C_\ell(f)$ with respect to frequency $f$ at $f=f_\ell$. This upper bound is independent of $\xx$.
Consequently, $\Phi_L(\xx)\le\sum_\ell C_\ell''(f_\ell)/(8\pi^2L)$ for all $\xx\in\RR^{N_t+N_r}$. A positive eigenvalue of the Hessian would make the quadratic in $\xx$ unbounded above along the corresponding eigenvector, contradicting the bound.
\end{IEEEproof}

We may thus write
\begin{equation}
 \Phi_L(\xx)=c_0+\mathbf b^{\mathsf T}\xx
 -\tfrac12\xx^{\mathsf T}\QQ\xx,\qquad \QQ\succeq0.
 \label{eq:quad}
\end{equation}
Adding a common delay to either array multiplies \eqref{eq:G} by a scalar of unit modulus. These two independent shifts leave the rate unchanged, so $\QQ$ is singular. Boundedness also implies that $\mathbf b$ is orthogonal to the null space of $\QQ$, since otherwise a shift along a null vector could increase $\Phi_L$ without limit. Hence the stationarity condition is consistent, and the Moore--Penrose inverse gives the minimum-norm maximizer,
\begin{equation}
 \QQ\xx=\mathbf b,\qquad
 \xx_{\rm quad}=\QQ^\dagger\mathbf b.
 \label{eq:linear}
\end{equation}
Individual lower and upper delay limits give a convex quadratic program; in the unconstrained case, subtracting the minimum delay at each array makes all delays nonnegative without changing the rate.

To form \eqref{eq:quad}, let $\ee_i=\partial\mathbf X/\partial x_i$ be the binary mask selecting one transmit column or one receive row. Then
\begin{equation}
 \frac{\partial\mathbf A_\ell}{\partial x_i}=\mathcal M_\ell(\ee_i),\qquad
 \frac{\partial\mathbf Z_\ell}{\partial x_i}
 =2\mathcal M_\ell(\mathbf X\odot\ee_i).
 \label{eq:AZderiv}
\end{equation}
Differentiating the first two terms of \eqref{eq:phi} and summing as in \eqref{eq:Phi} gives the affine gradient $\nabla\Phi_L(\xx)=\mathbf b-\QQ\xx$. Thus $\mathbf b=\nabla\Phi_L(\mathbf0)$ and $\QQ\mathbf e_i=\mathbf b-\nabla\Phi_L(\mathbf e_i)$ for the $i$th coordinate vector $\mathbf e_i$. This construction uses only the center SVDs and powers and requires no frequency integration.

The remainder in \eqref{eq:expansion} also bounds the loss incurred by optimizing the quadratic model. On a compact feasible set, suppose its magnitude is at most $Kh^4$ uniformly in $\xx$. If $\widehat{\xx}$ maximizes $\Phi_L$ and $\xx^\star$ maximizes $R_L$ on this set, then $\Phi_L(\xx^\star)\le\Phi_L(\widehat{\xx})$. Applying the remainder bound at both points gives
\begin{equation}
 0\le R_L(\xx^\star)-R_L(\widehat{\xx})\le 2Kh^4.
 \label{eq:loss}
\end{equation}
The bound leaves $K$ unspecified; it depends on the array configuration and the feasible delay set.

\emph{Connection with delay-spread minimization:} Suppose each $\HH_\ell$ has rank one and equal-magnitude entries, with $p_{\ell,1}>0$ in at least one subband. Its dominant singular vectors have constant-modulus entries. Thus $A_{\ell,1,1}=\sigma_{\ell,1}\overline X$ and $Z_{\ell,1,1}=\sigma_{\ell,1}\overline{X^2}$, where the bar denotes the mean over antenna pairs. Since only one stream is active in each powered subband, \eqref{eq:phi} becomes
\begin{equation}
 \phi_{\ell,1}=-\frac{p_{\ell,1}\sigma_{\ell,1}^2}{\nu+p_{\ell,1}\sigma_{\ell,1}^2}
 \big(\overline{X^2}-\overline X^{\,2}\big).
 \label{eq:rankone}
\end{equation}
Maximizing $\Phi_L$ therefore reduces to minimizing the variance of the effective delays, as in \cite{mojahedian2022spatial}. With several active spatial modes, the mode-dependent gains and interference terms in \eqref{eq:phi} determine the delay design.

\subsection{Local Refinement Over the Full Band}
\label{sec:refinement}

For wide subbands, higher-order terms in \eqref{eq:expansion} can affect the optimal delays, motivating refinement through the exact gradient of \eqref{eq:rate}. With the mask in \eqref{eq:AZderiv},
\begin{equation}
 \frac{\partial\mathbf G_\ell}{\partial x_i}
 =-j2\pi\delta\,\mathcal M_\ell\!\left(\ee_i\odot
 e^{-j2\pi\delta\mathbf X}\right).
 \label{eq:Gderiv}
\end{equation}
Since the powers are fixed, differentiating \eqref{eq:sinr} gives (suppressing $\ell$)
\begin{equation}
 \frac{\partial\mathrm{SINR}_k}{\partial x_i}=
 \frac{p_k\,\frac{\partial |G_{k,k}|^2}{\partial x_i}
 -\mathrm{SINR}_k\sum_{j\ne k}p_j\,\frac{\partial |G_{k,j}|^2}{\partial x_i}}
 {\nu+\sum_{j\ne k}p_j|G_{k,j}|^2},
 \label{eq:sinrgrad}
\end{equation}
where $\frac{\partial |G_{k,j}|^2}{\partial x_i}=2\Rea\!\left\{G_{k,j}^*\frac{\partial G_{k,j}}{\partial x_i}\right\}$. Integration over the subbands gives
\begin{equation}
 \frac{\partial R_L(\xx)}{\partial x_i}=\frac{1}{B\ln 2}
 \sum_{\ell,k}\int_{-h/2}^{h/2}
 \frac{1}{1+\mathrm{SINR}_{\ell,k}}
 \frac{\partial\mathrm{SINR}_{\ell,k}}{\partial x_i}\,d\delta.
 \label{eq:exactgrad}
\end{equation}
Gradient-based refinement of $R_L$ is local and may converge to a suboptimal solution.

\section{Numerical Results}\label{sec:results}

We use the array geometry of \cite{mojahedian2022spatial} with $N_t=N_r=64$, $D=30$~m, $f_c=300$~GHz, $d_t=d_r=\sqrt{\lambda D/64}$, $\lambda=c/f_c$, and $\theta_t=\varphi=0$. We fix $P$ and $N_0$ so that $P/(N_0B)$ is 10~dB at $B=20$~GHz. Thus, throughout the bandwidth sweep,
\begin{equation}
 \nu(B)=0.1\,\frac{B}{20\,\mathrm{GHz}},\qquad
 \mathrm{SNR}_{\mathrm{dB}}(B)=10\log_{10}\!\frac{1}{\nu(B)}.
 \label{eq:snrB}
\end{equation}
For each $(\theta_r,B,L)$, we recompute the subband-center SVDs and power allocation, which are kept identical across the delay designs under comparison.

The delay spread criterion minimizes the variance of the entries of $\mathbf X$ \cite[eq.~(19)]{mojahedian2022spatial}. Let $r_n$, $c_m$, and $\bar\tau$ denote the row, column, and overall means of the propagation delays. Setting $\mu=0$ in \cite[eqs.~(20) and~(21)]{mojahedian2022spatial} gives the delay spread solution used in our simulations,
\begin{equation}
 \alpha_m=\bar\tau-c_m,\qquad \beta_n=-r_n.
 \label{eq:baseline}
\end{equation}
This choice centers the delay matrix along its rows and columns, weighting all antenna pairs equally, whereas \eqref{eq:phi} accounts for their contributions to the active streams.

\begin{figure}[!t]
\centering
\includegraphics[width=\columnwidth]{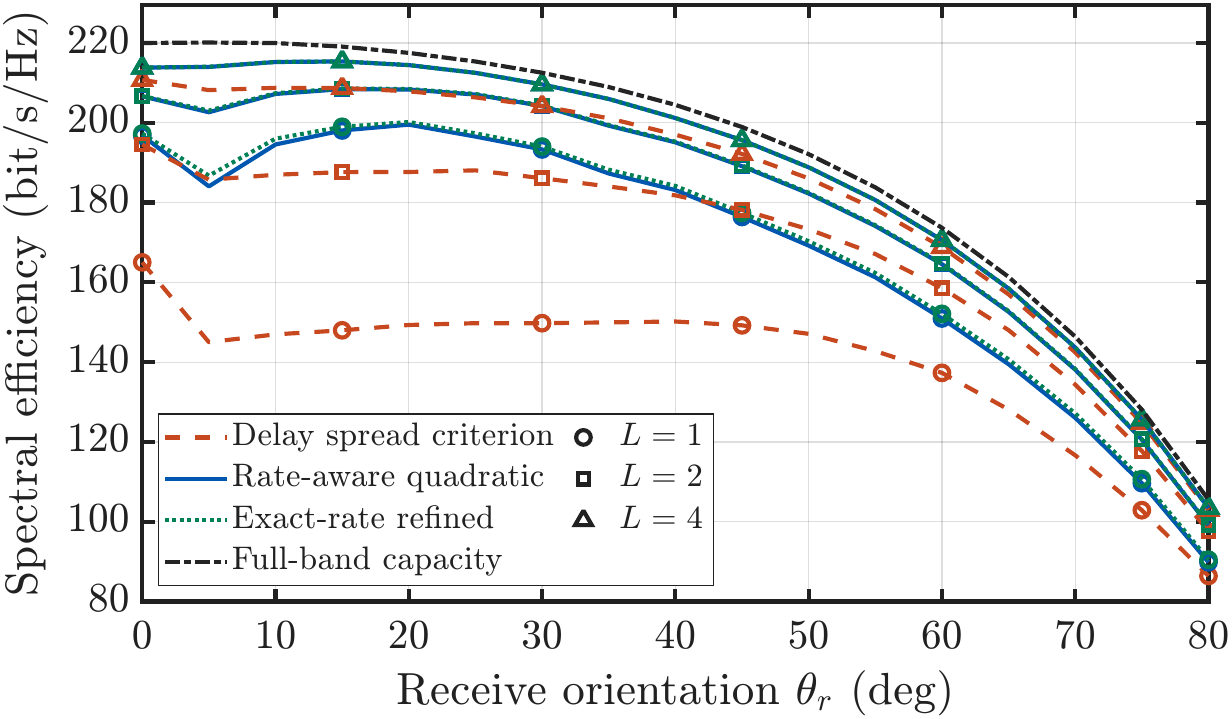}
\caption{Spectral efficiency versus receive orientation at $B=20$~GHz. Markers distinguish $L=1,2,4$. The capacity curve is common to all three cases.}
\label{fig:angle}
\end{figure}

\begin{figure}[!t]
\centering
\includegraphics[width=\columnwidth]{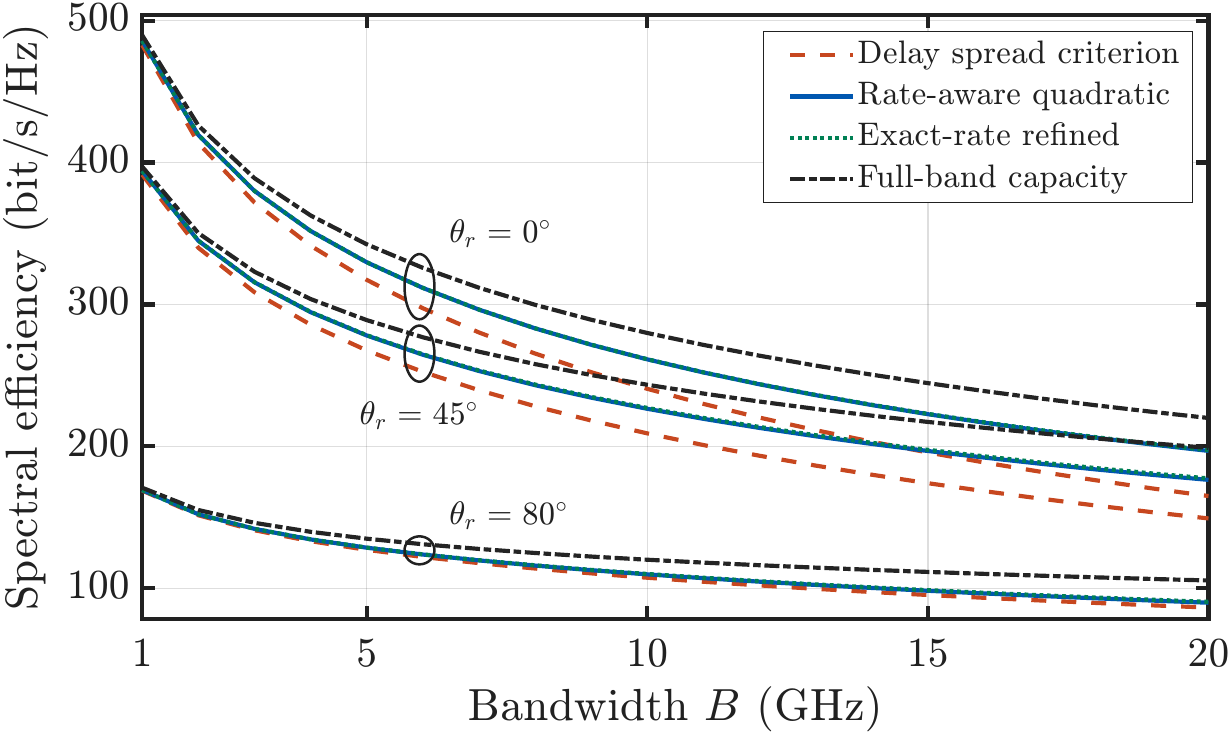}
\caption{Spectral efficiency versus bandwidth for $L=1$ at fixed transmit power and noise spectral density. Each oval groups the curves for one receive orientation.}
\label{fig:bandwidth}
\end{figure}

\begin{figure}[!t]
\centering
\includegraphics[width=\columnwidth]{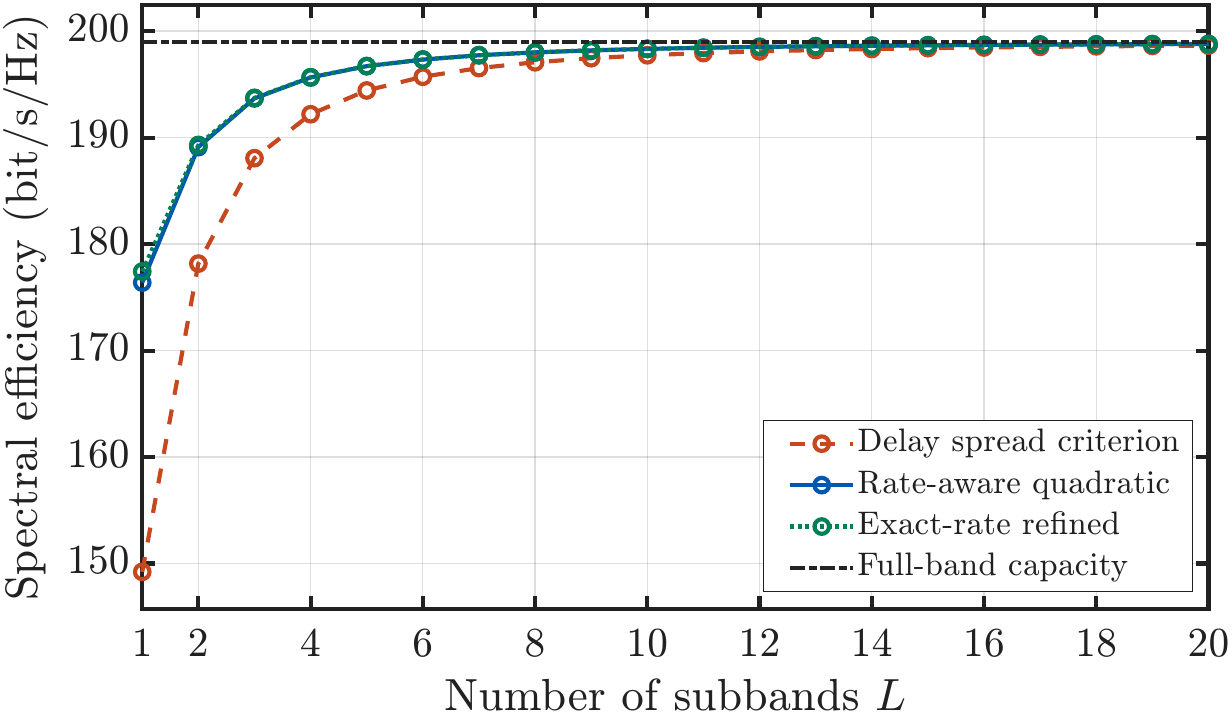}
\caption{Spectral efficiency versus the number of subbands at $\theta_r=45^\circ$ and $B=20$~GHz. Each integer $L$ from 1 to 20 is evaluated separately.}
\label{fig:L}
\end{figure}

We compare the delay spread criterion, the quadratic design, and local refinement. To refine the delays, we run a limited-memory BFGS search from \eqref{eq:baseline} and another from $\xx_{\rm quad}$ in \eqref{eq:linear}. We allow up to 55 iterations per run and keep the better solution. At each step we subtract the mean delay at each array. We evaluate all three designs using \eqref{eq:rate}.

\emph{Receive orientation.}
The parallel arrays in Fig.~\ref{fig:angle} illustrate a limitation of the delay spread criterion already observed in \cite[Fig.~8]{mojahedian2022spatial}. At $\theta_r=0^\circ$ and $L=1$, the link achieves $197.3$~bit/s/Hz with no corrective delays. Minimizing delay spread reduces this rate to $165.0$~bit/s/Hz. The quadratic design achieves $196.8$~bit/s/Hz, and refinement recovers $197.3$~bit/s/Hz. With a $5^\circ$ angular step, the largest gain over the delay spread criterion occurs at around $15^\circ$. At that angle, refinement raises the rate from $148.0$ to $199.0$~bit/s/Hz. At $80^\circ$ the gain narrows to $4.1$~bit/s/Hz.

\emph{Bandwidth.}
In Fig.~\ref{fig:bandwidth}, the full-band capacity decreases with $B$ as the noise power rises. With $L=1$, the precoder, combiner, and stream powers also remain fixed across an increasingly wide band. To assess the additional loss under this restriction, we compare the gap to capacity at each bandwidth. At $45^\circ$, as $B$ increases from 1 to 20~GHz, the gap grows from $5.7$ to $49.7$~bit/s/Hz under the delay spread criterion of \cite{mojahedian2022spatial}, but only from $3.0$ to $21.5$~bit/s/Hz after refinement. At 20~GHz, the refined design retains $86$--$90\%$ of capacity across the three orientations, compared with $75$--$82\%$ for the delay spread criterion.

\emph{Number of subbands.}
Fig.~\ref{fig:L} shows how the choice of delays affects the number of SVDs needed at $\theta_r=45^\circ$. With one subband, refinement achieves $177.4$~bit/s/Hz, within $0.8$~bit/s/Hz of the delay spread criterion with two. With two subbands, the quadratic design alone achieves $189.1$~bit/s/Hz, slightly more than the $188.1$~bit/s/Hz obtained with three subbands under the delay spread criterion. For $L=1$, the quadratic design improves on the delay spread criterion by $27.2$~bit/s/Hz, and refinement adds a further $1.0$~bit/s/Hz. For $L=4$, the total gain falls to $3.47$~bit/s/Hz, of which refinement contributes only $0.02$~bit/s/Hz. By $L=20$, all three designs are within $0.32$~bit/s/Hz of capacity.

Across the three sweeps, refinement improves the spectral efficiency of the quadratic design by less than $1\%$ in 124 of the 125 distinct configurations. The largest improvement is $1.46\%$ at $\theta_r=5^\circ$, $B=20$~GHz, and $L=1$. The quadratic design thus captures most of the benefit of local refinement in the simulated configurations, suggesting that the iterative search in Section~\ref{sec:refinement} can often be omitted.

\section{Conclusion}\label{sec:conclusion}
Per-antenna delays leave the rate at each subband center unchanged, yet their effect on the rate between centers can be substantial. Maximizing the mean rate curvature yields a concave quadratic problem whose coefficients follow from the same SVDs used for transmission. In the simulated link, most of the improvement over the delay spread criterion comes from the quadratic design alone. With only one or two subbands, changing the delays can recover much of the rate otherwise gained by adding a subband. As the subbands narrow, the choice of delays matters less, consistent with the $h^2$ scaling in \eqref{eq:expansion}.

\appendices
\section{Expansion of the Subband Rate}
\label{app:rate}
Suppressing $\ell$ and setting $t=2\pi\delta$, we obtain from \eqref{eq:Gexp} and \eqref{eq:Scoeff}
\begin{align}
 \mathrm{SINR}_k
 &=\frac{S_{0,k}+tS_{1,k}+t^2S_{2,k}}{\nu+t^2 I_{2,k}}+\mathcal O(t^3)\nonumber\\
 &=\frac{S_{0,k}+tS_{1,k}}{\nu}
 +t^2\!\left(\frac{S_{2,k}}{\nu}-\frac{S_{0,k}I_{2,k}}{\nu^2}\right)
 +\mathcal O(t^3).
 \label{eq:sinrchange}
\end{align}
At $z=S_{0,k}/\nu$, the first two derivatives of $\log_2(1+z)$ are $\nu/[(\nu+S_{0,k})\ln 2]$ and $-\nu^2/[(\nu+S_{0,k})^2\ln 2]$. Substitution and summation over the streams yield
\begin{equation}
\begin{aligned}
 r_\ell(\delta;\xx)={}&r_\ell(0;\xx)+\frac{t}{\ln 2}\sum_k\frac{S_{1,k}}{\nu+S_{0,k}}\\
 &+\frac{t^2}{\ln 2}\sum_k\phi_{\ell,k}(\xx)+\mathcal O(t^3),
\end{aligned}
 \label{eq:logseries}
\end{equation}
where the second-order coefficient is given by \eqref{eq:phi}.

\section{Bound on the Rate Curvature}
\label{app:bound}
For fixed $\xx$ and $\ell$, the gap $g_\ell(\delta)=C_\ell(f_\ell+\delta)-r_\ell(\delta;\xx)$ is nonnegative because $C_\ell(f_\ell+\delta)$ allows optimal processing and power allocation under the same normalized power constraint $P_\ell$. At $\delta=0$, \eqref{eq:G} diagonalizes the channel and \eqref{eq:discretewf} solves \eqref{eq:envelope}, so $g_\ell(0)=0$. Twice differentiability at this minimum gives $0\le g_\ell''(0)=C_\ell''(f_\ell)-\partial^2 r_\ell(0;\xx)/\partial\delta^2$. Evaluating the latter derivative using \eqref{eq:logseries} yields \eqref{eq:curvaturebound}.

\bibliographystyle{IEEEtran}
\bibliography{References}

\end{document}